\documentclass[aps,pre,onecolumn]{revtex4-2}
\usepackage{mathtools}
\usepackage{amsmath}
\usepackage{amssymb}
\usepackage{graphicx}
\usepackage{dcolumn}
\usepackage{bm}
\usepackage{natbib}		
\usepackage{color}

\def\w{\omega}

\newcommand{\new}[1]{{ #1}}

\begin{document}
\title{Chaos in coupled phase oscillators in the presence of reversibility}

\author{Arkady Pikovsky}
\affiliation{Institute of Physics and Astronomy, University of Potsdam,
Karl-Liebknecht-Str. 24/25, 14476 Potsdam-Golm, Germany}
\email{pikovsky@uni-potsdam.de}

\date{\today}

\begin{abstract}
Reversibility of dynamical equations implies some degree of symmetry between forward and backward evolution in time. Considering the minimal model of three coupled theta-neurons, we show that depending on the dimension of the fixed set of the corresponding involution transformation, chaos in a reversible system can be conservative or a dissipative attractor. We show that, in many cases, irrespective of reversibility, chaotic dissipative attracting sets are not strange but possess an apparently smooth invariant measure. 
\end{abstract}

\maketitle

\section{Introduction}
\label{sec:intro}
Dynamics of coupled self-sustained oscillators attracts large attention because of numerous applications in physics, life sciences, and engineering. For weak coupling, one can universally simplify the original equations to the phase dynamics~\cite{Kuramoto-84,nakao2016phase,monga2019phase}. While the dynamics of coupled phase oscillators is relatively simple for two units, starting with three units, one observes nontrivial properties of synchronization patterns and chaos~\cite{Topaj-Pikovsky-02,Popovych-Maistrenko-Tass-05,bick2011chaos,bick2016chaos}. Of special interest is the simplest case of three coupled phase equations. Here, the dynamics on a three-torus can be reduced to a two-dimensional invertible torus map; transition to chaos in such maps has already been studied at the beginning of chaos studies~\cite{grebogi1985attractors,kim1985renormalization,baesens1991three}. These investigations of continuous dynamical systems on tori of dimension three and larger were inspired by the Newhouse-Ruelle-Takens theorem~\cite{newhouse1978occurrence}, which states that a quasiperiodic flow on such a torus is structurally unstable: small perturbations of the velocity field can produce uniformly hyperbolic strange attractors. However, these hyperbolic attractors are practically not detectable in numerical experiments.

There are two main types of chaotic dynamics~\cite{Ott-book-02}: dissipative strange attractors and conservative chaos (the latter typically coexists in the phase space with quasiperiodic islands). Dissipative systems have a definite ``arrow of time'', so that attractors in forward and backward time (repellers) are different. In conservative systems, the phase volume is conserved, and attractors and repellers are not possible. Between these two classes are reversible systems~\cite{Sevrjuk-86,lamb1998time,lerman2012breakdown}, which can demonstrate chaotic sets of both types~\cite{politi1986coexistence,quispel1989conservative,roberts1992chaos,tiwari2024new,emelianova2020third,kazakov2019appearance,kazakov2018scenario,emelianova2021emergence,li2022multi,ariel2020conservative,whitney2024ballistic}. Reversible systems have a certain symmetry with respect to evolution forward and backward in time. Trajectories can be symmetric, and then they behave similarly to those in conservative systems, or constitute symmetric pairs, and then each attractor has a corresponding symmetric repeller. Bifurcations in such systems also have special properties~\cite{roberts1992chaos,bolotin2001local,xu2008codimension,wagenknecht2005two,wagenknecht2002homoclinic,burylko2025reversible,gonchenko20221,lerman2012breakdown}

The reversibility property has been explored in many cases of the phase dynamics~\cite{tsang1991reversibility,Topaj-Pikovsky-02,altmann2006nontwist,gonchenko2017phenomenon,burylko2018coexistence,laing2018chaos,burylko2023time,kruglov2019dynamics}. However, different types of reversibility can have different implications on the chaotic dynamics, and the goal of this paper is to clarify this issue on the simplest example of three coupled phase oscillators (we will mainly explore theta-neurons, but will present some results for Winfree oscillators). 

\section{Reversibility in three coupled phase oscillators}
\label{sec:3}

In this paper, we focus on the simplest case where chaotic dynamics is possible, namely on a system of three coupled phase oscillators (see Refs.~\cite{Topaj-Pikovsky-02,burylko2023time} for effects of reversibility for two phase oscillators). Definitely, not all setups are compatible with reversibility, but the case where the dynamical equations depend only on cos-functions of the variables belongs to this class:
\begin{equation}
\begin{aligned}
\dot\theta_1&=G_1(\cos\theta_1,\cos\theta_2,\cos\theta_3)\;,\\
\dot\theta_2&=G_2(\cos\theta_2,\cos\theta_3,\cos\theta_1)\;,\\
\dot\theta_3&=G_3(\cos\theta_3,\cos\theta_1,\cos\theta_2)\;.
\end{aligned}
\label{eq:g3o}
\end{equation}
We note here that, equivalently, one could assume that only sine functions enter the equations, due to the change of variables $\cos(\theta-\pi/2)=\sin\theta$.

Because $\cos$ is an even function, the trivial involution $\mathcal{R}_1$
\begin{equation}
\mathcal{R}_1:\quad \theta_k\to -\theta_k,\quad k=1,2,3,
\label{eq:p1}
\end{equation}
together with inversion of time $t\to -t$
leaves Eqs.~\eqref{eq:g3o} invariant. The dimension of the set of fixed points of the involution transformation plays an important role. If a trajectory crosses this fixed set once, then it consists of two symmetric parts (which are transformed to each other by the involution). Such a trajectory can, for example, connect an attractor and a repeller, so it does not give rise to a recurrent conservative behavior. If a trajectory crosses the fixed set twice, then it is necessarily periodic and symmetric with respect to the involution. Such a trajectory is typical for conservative dynamics.

For the involution $\mathcal{R}_1$, the fixed set is just one point, $\theta_1=\theta_2=\theta_3=0$, so the dimension of the set is zero. A symmetric trajectory should cross the set of fixed points twice, which in this case means that the point $\theta_1=\theta_2=\theta_3=0$ should lie on a periodic orbit. Such a situation is rather degenerate and cannot be expected to occur in generic systems of type \eqref{eq:g3o}.

To possess an involution with a higher dimension of the set of fixed points, system~\eqref{eq:g3o} should have an additional symmetry. As discussed in Refs.~\cite{Topaj-Pikovsky-02,burylko2018coexistence}, another involution exists if the dynamical equations allow for a permutation of two oscillators (we choose here oscillators $1$ and $3$):
\begin{equation}
G_1(x,y,z)=G_3(z,y,x),\quad G_2(y,z,x)=G_2(y,x,z)\;.
\label{eq:as}
\end{equation}
The corresponding involution $\mathcal{R}_2$ reads
\begin{equation}
\mathcal{R}_2:\quad \theta_1\to -\theta_3,\quad \theta_2\to -\theta_2,\quad \theta_3\to -\theta_1\;.
\label{eq:p2}
\end{equation}
\new{We stress that in our setup the ``additional'' time-reversal symmetry $\mathcal{R}_2$ appears as an ``interaction'' of the original symmetry $\mathcal{R}_1$ with the permutation symmetry.}
The fixed set of $\mathcal{R}_2$ is the line $\theta_2=0,\theta_1+\theta_3=0$, and images of a line under dynamical evolution in a three-dimensional phase space can generally intersect with the line, thus begetting a set of symmetric periodic orbits. \new{A symmetric orbit can be of a saddle type or be elliptic (mulitpliers $e^{\pm i\psi}$, $\psi\neq 0,\pi$). Because ellipticity follows from reversibility, it is a robust property. According to KAM theory for reversible systems~\cite{Sevrjuk-86}, most of the neighborhood of the elliptic point is occupied by invariant KAM-tori, so that the dynamics is to a large extent conservative. The situation is, however, subtle, because, as has been proven in~\cite{lamb2004newhouse,delshams2013abundance,Gonchenko_etal-14}, the existence of sources and sinks in small resonance zones between these tori (due to the Newhouse phenomenon of wild hyperbolicity) holds for generic reversible systems. It is not clear whether one can practically observe these sources and sinks, as they can have extremely small basins.}  In conclusion, we expect a conservative dynamics to occur \new{(at least locally in some regions of the phase space)} in a symmetric case \eqref{eq:as} possessing involution $\mathcal{R}_2$, but not in the generic case with involution $\mathcal{R}_1$ only.

\section{Example: coupled theta-neurons}
A popular example of coupled oscillators of type \eqref{eq:g3o} is a system of so-called theta-neurons~\cite{laing2018chaos,gutkin2022theta,augustsson2024co}. A generic model of many coupled theta-neurons reads 
\begin{equation}
\dot\theta_k=1-\cos\theta_k+(1+\cos\theta_k)(\eta_k+\kappa I(t,\theta_{j\neq k}))\;,
\label{eq:tn1}
\end{equation}
where the driving current $I$ includes external influences and pulses coming from other neurons. Typically, a pulse emitted by neuron $j$ is modeled with a waveform $(1-\cos\theta_j)^m$, where parameter $m$ defines the shape of the pulse\cite{ariaratnam2001phase}. Here, without loss of generality with respect to reversibility properties, we assume $m=1$, and write the system of three coupled theta-neurons as   
\begin{equation}
\begin{aligned}
\dot\theta_1&=1-\cos\theta_1+(1+\cos\theta_1)(\eta_1+\kappa(1-\cos\theta_2+1-\cos\theta_3)\;,\\
\dot\theta_2&=1-\cos\theta_2+(1+\cos\theta_2)(\eta_2+\kappa(1-\cos\theta_1+1-\cos\theta_3)\;,\\
\dot\theta_3&=1-\cos\theta_3+(1+\cos\theta_3)(\eta_3+\kappa(1-\cos\theta_1+1-\cos\theta_2)\;.\end{aligned}
\label{eq:tn3}
\end{equation}
For this system, which belongs to the class~\eqref{eq:g3o}, we consider cases of different permutation symmetries, which depend on the set of parameters $\eta_{1,2,3}$. \new{Calculations of Eqs.~\ref{eq:tn3} below are performed using the Runge-Kutta method of 4th order~\cite{Press-92}.}

\subsection{Fully symmetric case}
\begin{figure} [!h]
\centering
\includegraphics[width=0.49\columnwidth]{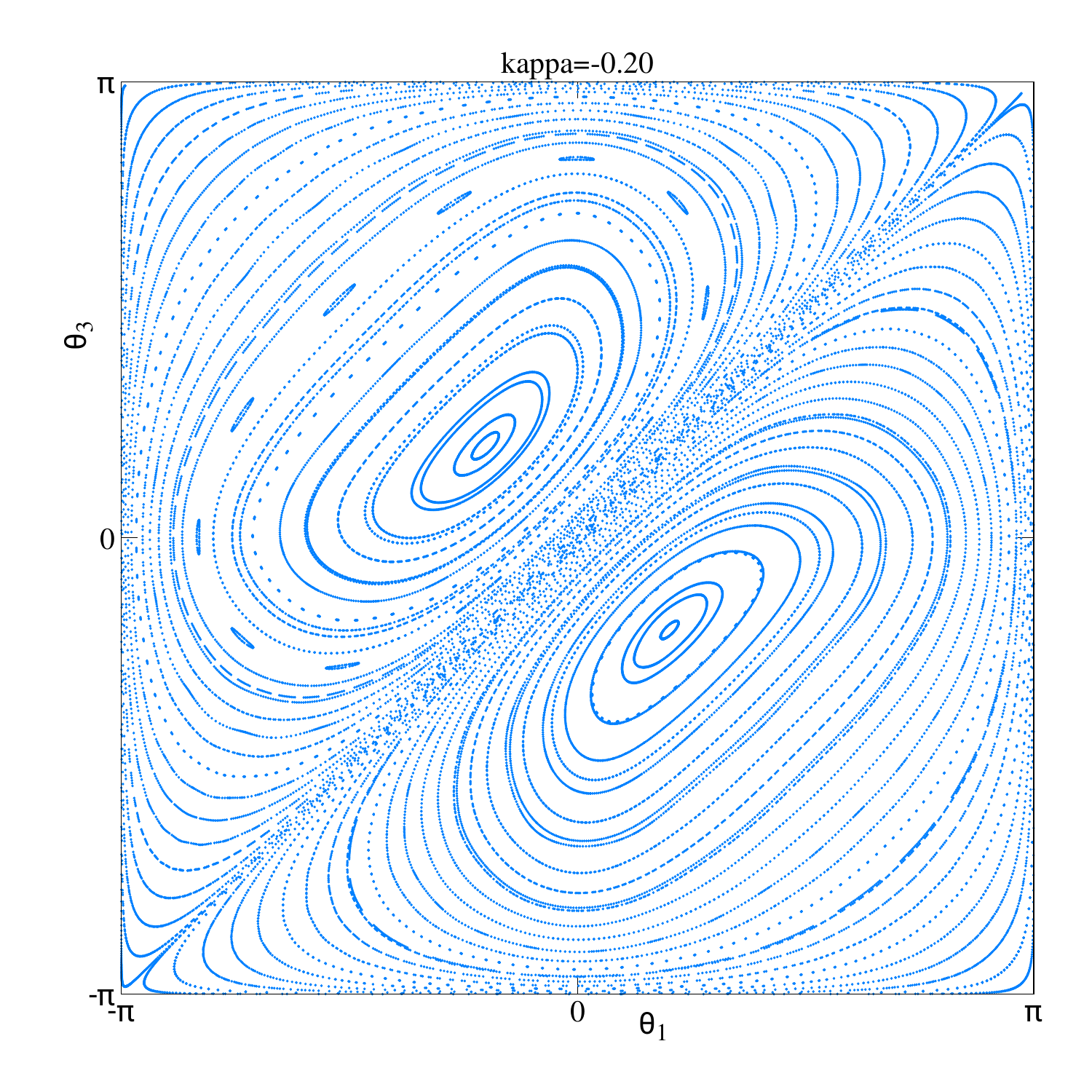}\hfill
\includegraphics[width=0.49\columnwidth]{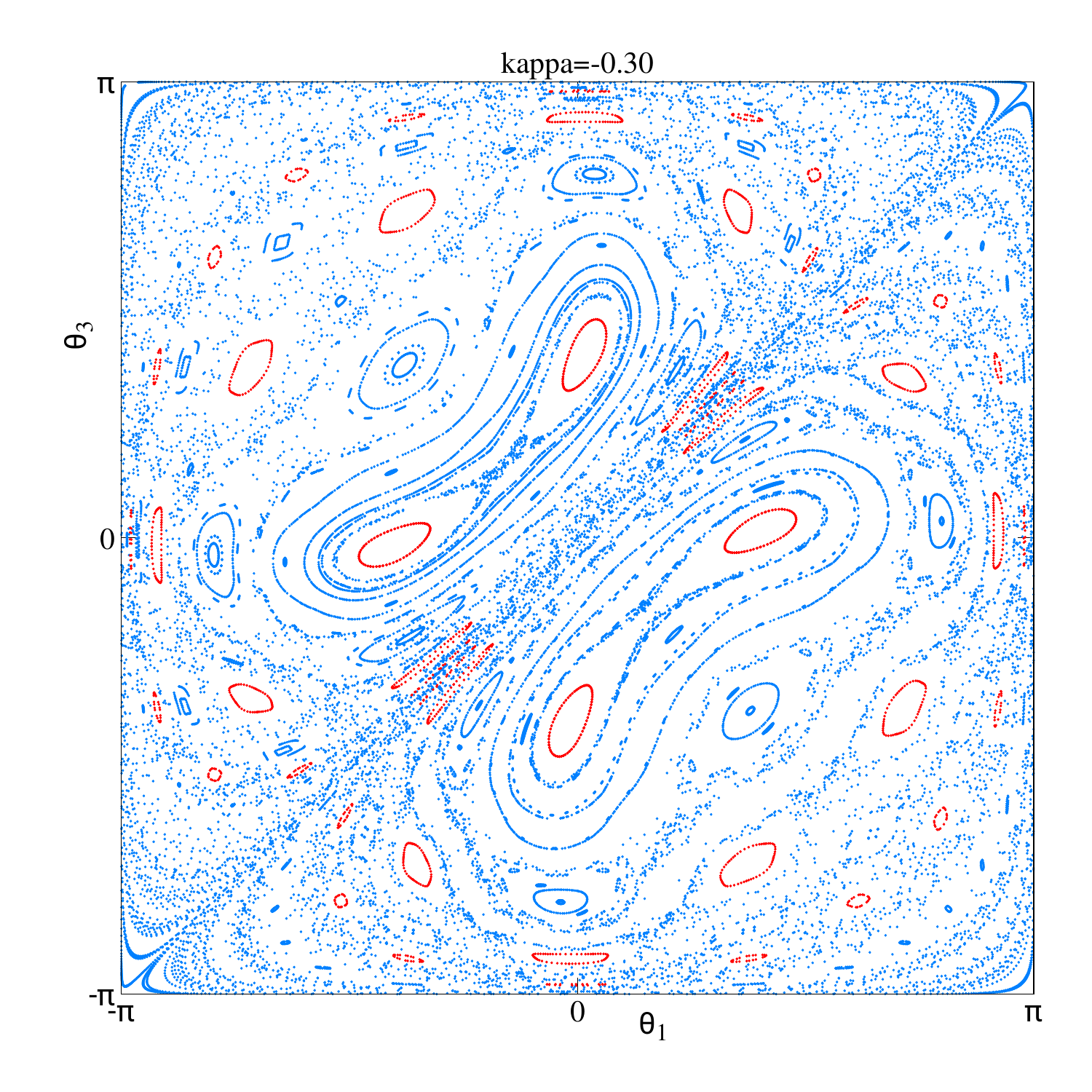}\\
\includegraphics[width=0.49\columnwidth]{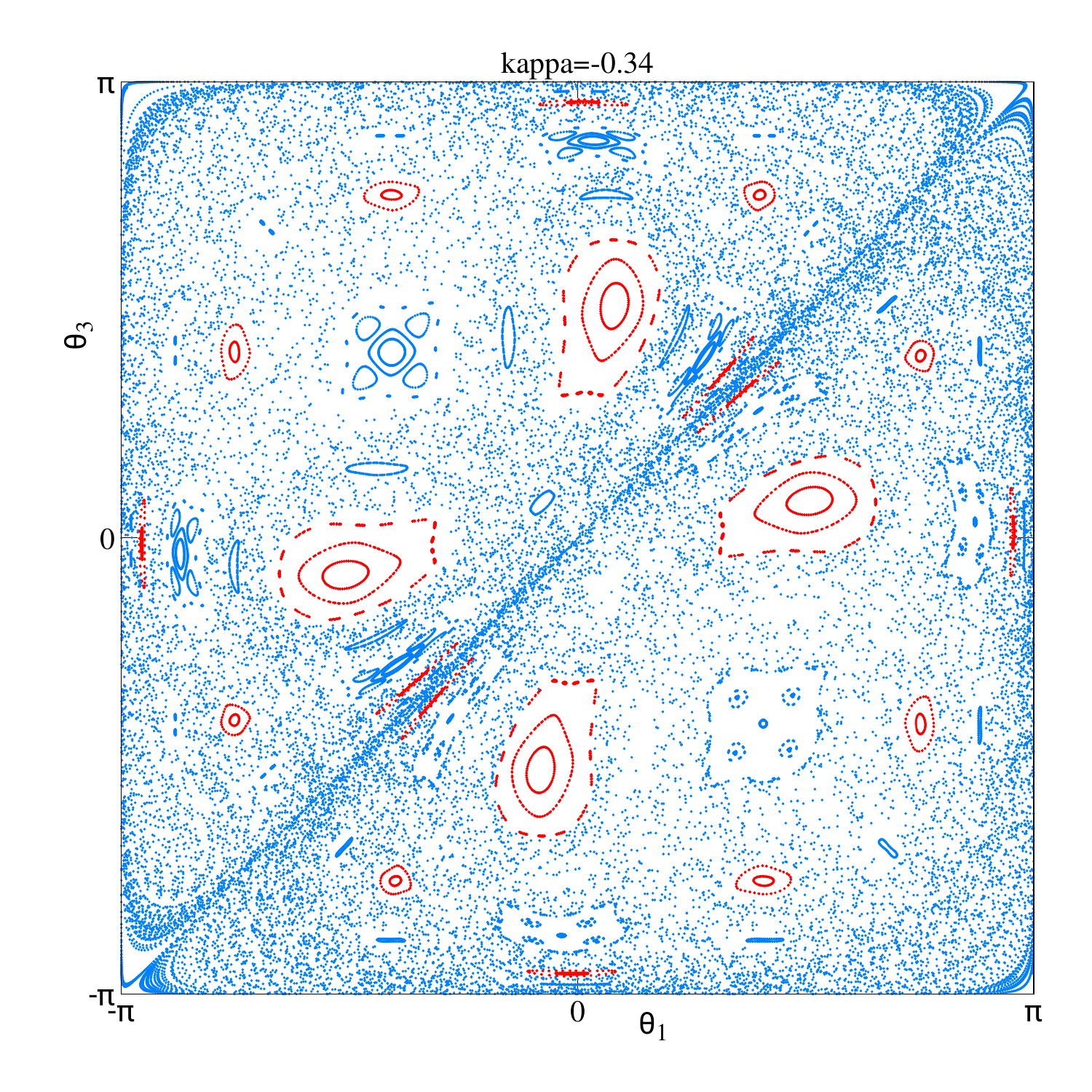}\hfill
\includegraphics[width=0.49\columnwidth]{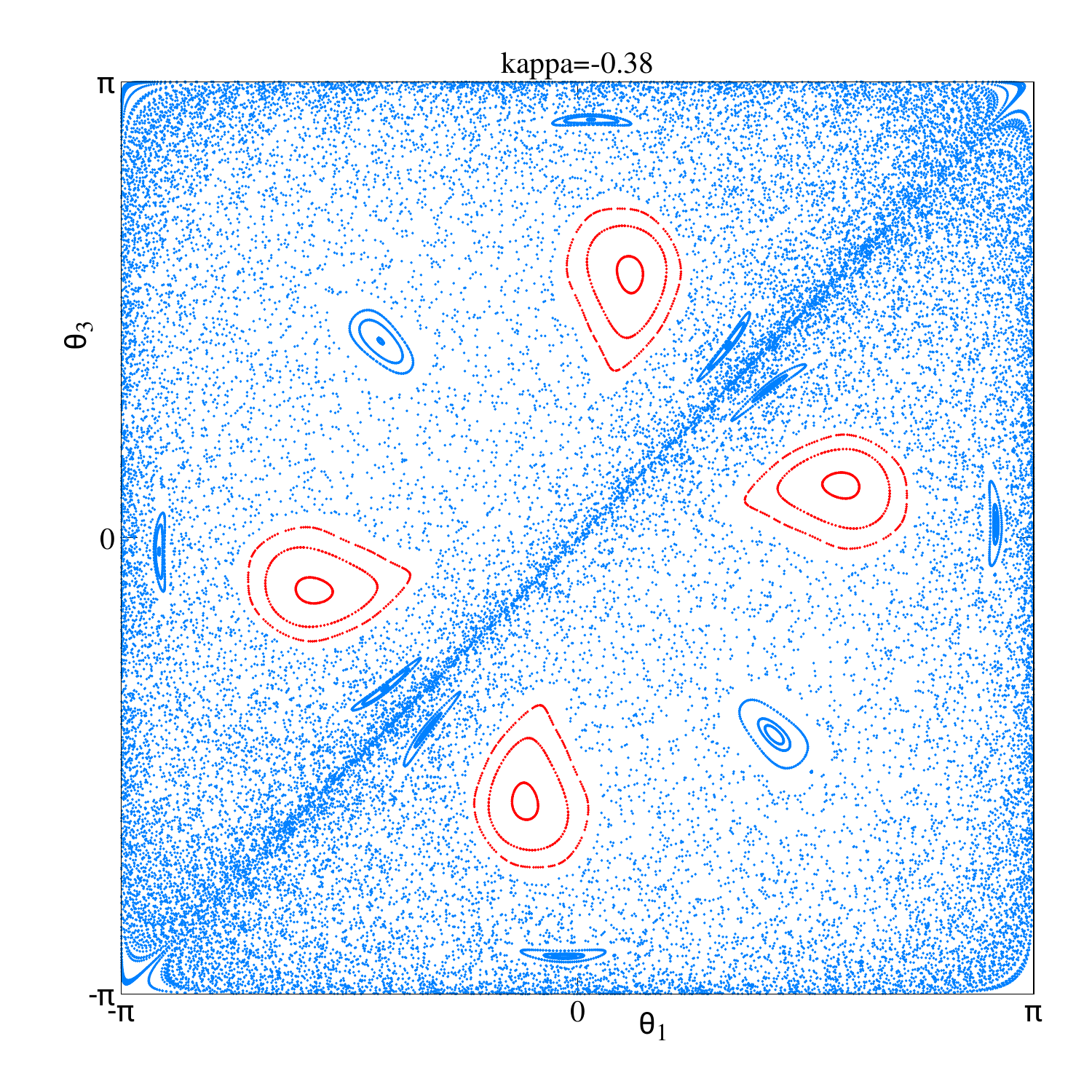}
\caption{Poincar\'e map (section $\theta_2=\pi$. Parameters $\eta_1=\eta_2=\eta_3=0.8$. Most initial conditions are chosen on the fixed set symmetry line $\theta_3=-\theta_1$ (blue dots), those chosen outside the symmetry line are shown with red dots. }
\label{fig:sym3}
\end{figure}

We first consider the fully symmetric case $\eta_1=\eta_2=\eta_3$, studied also in~\cite{laing2018chaos}. In Fig.~\ref{fig:sym3} we present the Poncar\'e map (using condition $\theta_2=\pi$) for several values of $\kappa$ and $\eta_1=0.8$. Many trajectories starting from different initial conditions are shown to reveal the organization of the phase space. In all cases, the pictures are typical of area-preserving two-dimensional maps, such as the standard map. The situation is close to integrable for $\kappa=-0.2$, but as $\kappa$ decreases, more and more chaotic regions appear, their total area grows, and at $\kappa=-0.38$ there are only a few regular islands. To see the role of the line $\theta_1+\theta_3=0$, which is the set of fixed points of the involution $\mathcal{R}_2$, we placed most of the initial conditions on this line (blue points in Fig.~\ref{fig:sym3}). However, these iterations possess void regions; to fill them, we had to start with initial conditions not belonging to the fixed set of $\mathcal{R}_2$ (red points). Remarkably, all the asymmetric trajectories shown are regular (although we cannot exclude the existence of chaotic trajectories that do not pass through $\theta_1+\theta_3=0$).

%
%
%

\subsection{Partial permutation symmetry}

\begin{figure} [!h]
\centering
\includegraphics[width=0.49\columnwidth]{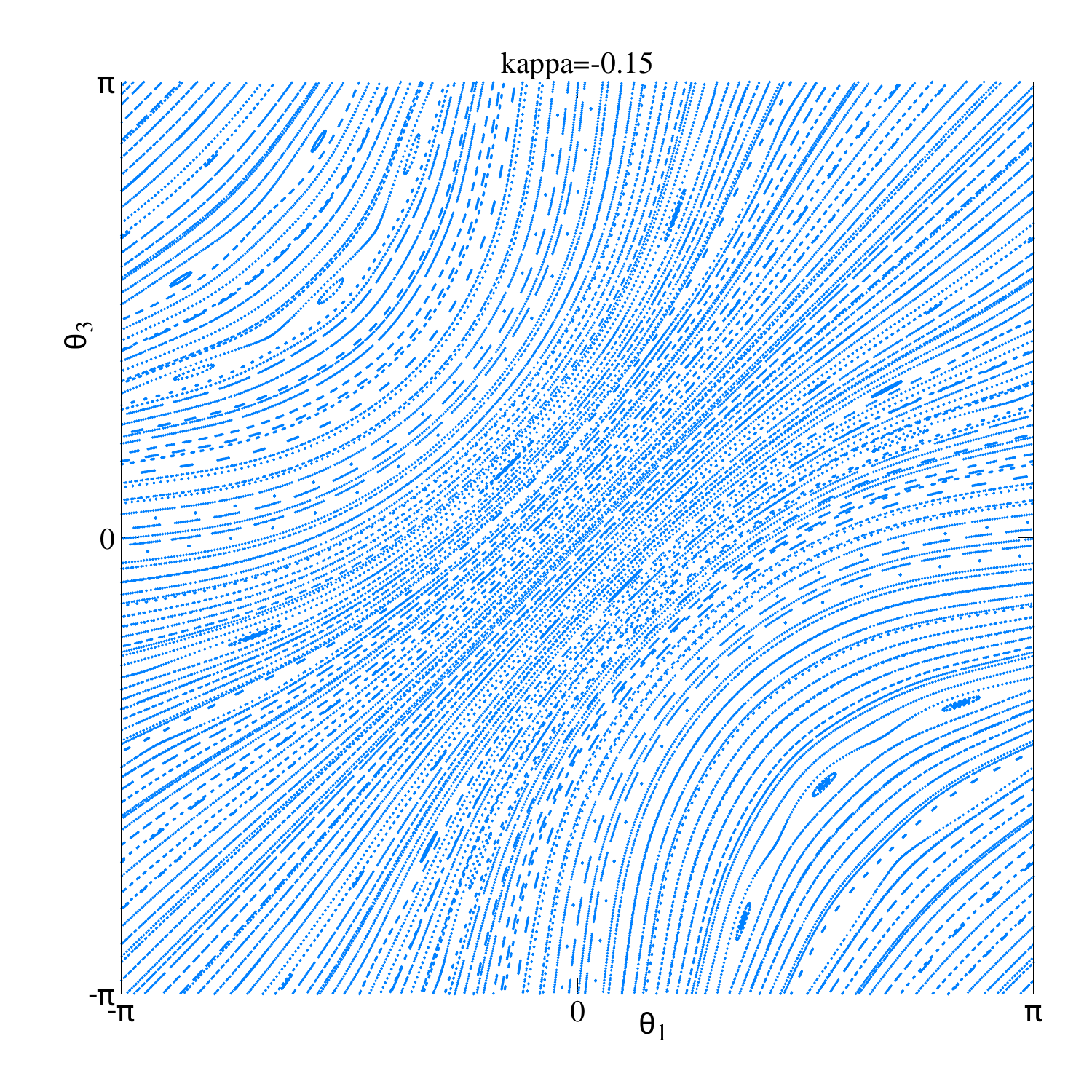}\hfill
\includegraphics[width=0.49\columnwidth]{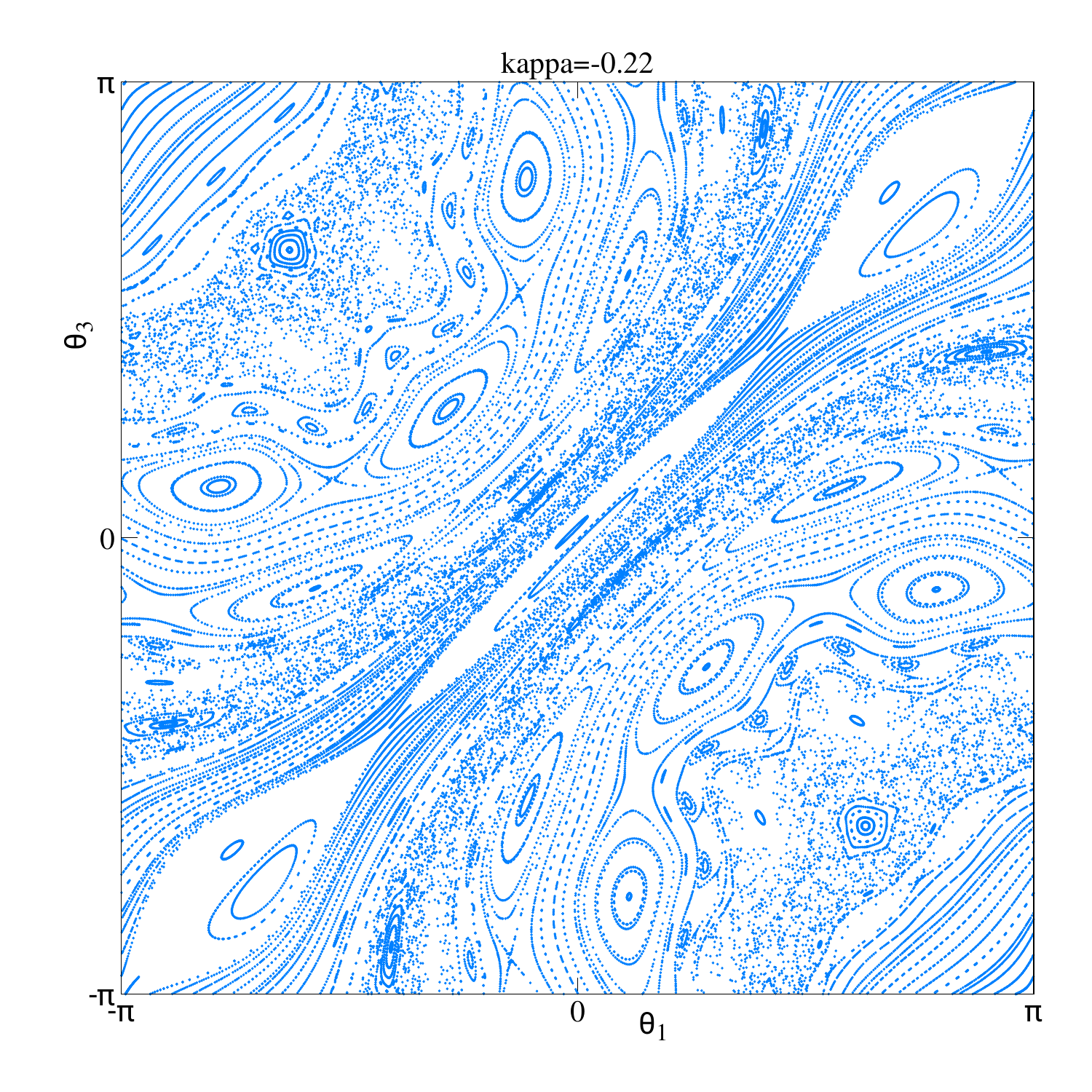}\\
\includegraphics[width=0.49\columnwidth]{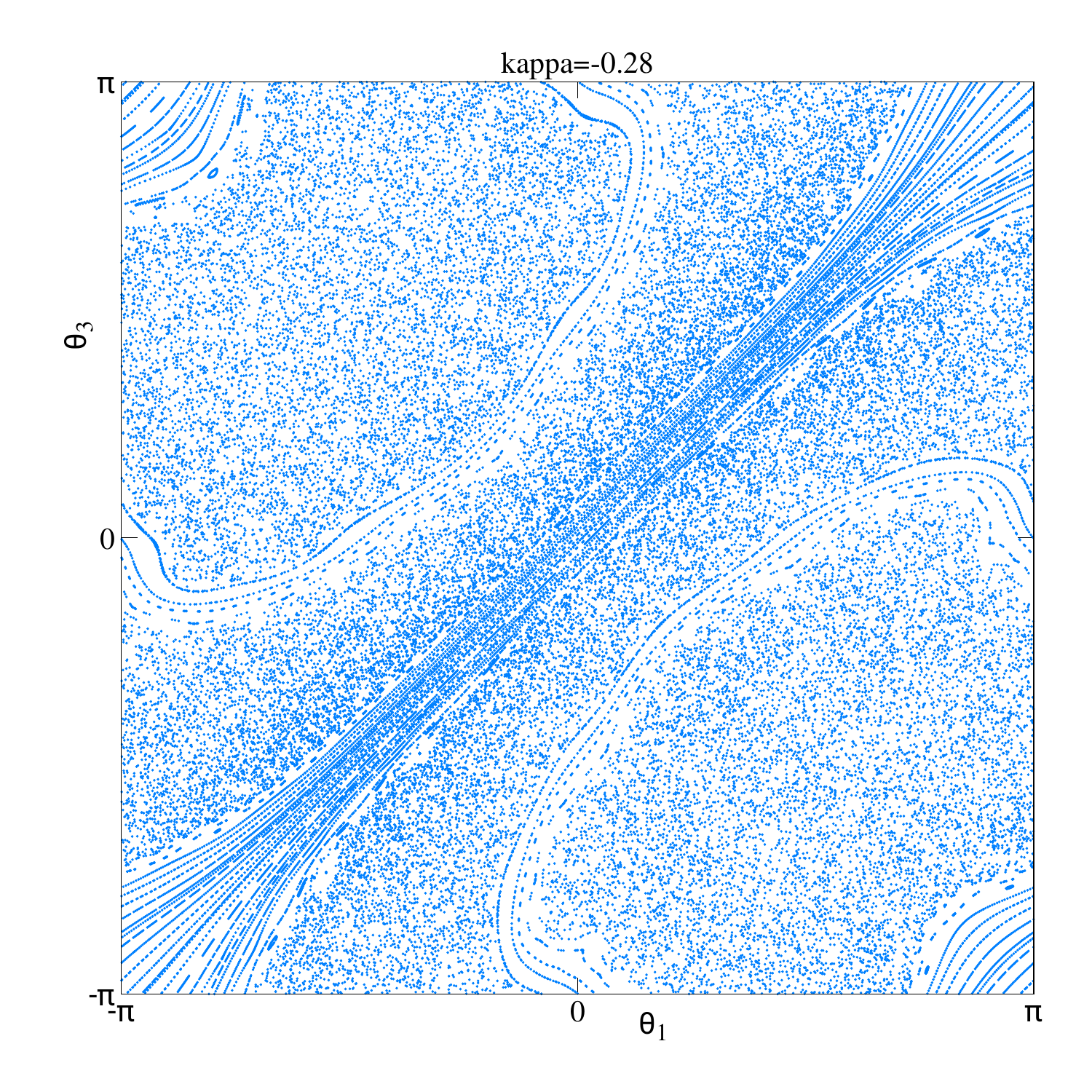}\hfill
\includegraphics[width=0.49\columnwidth]{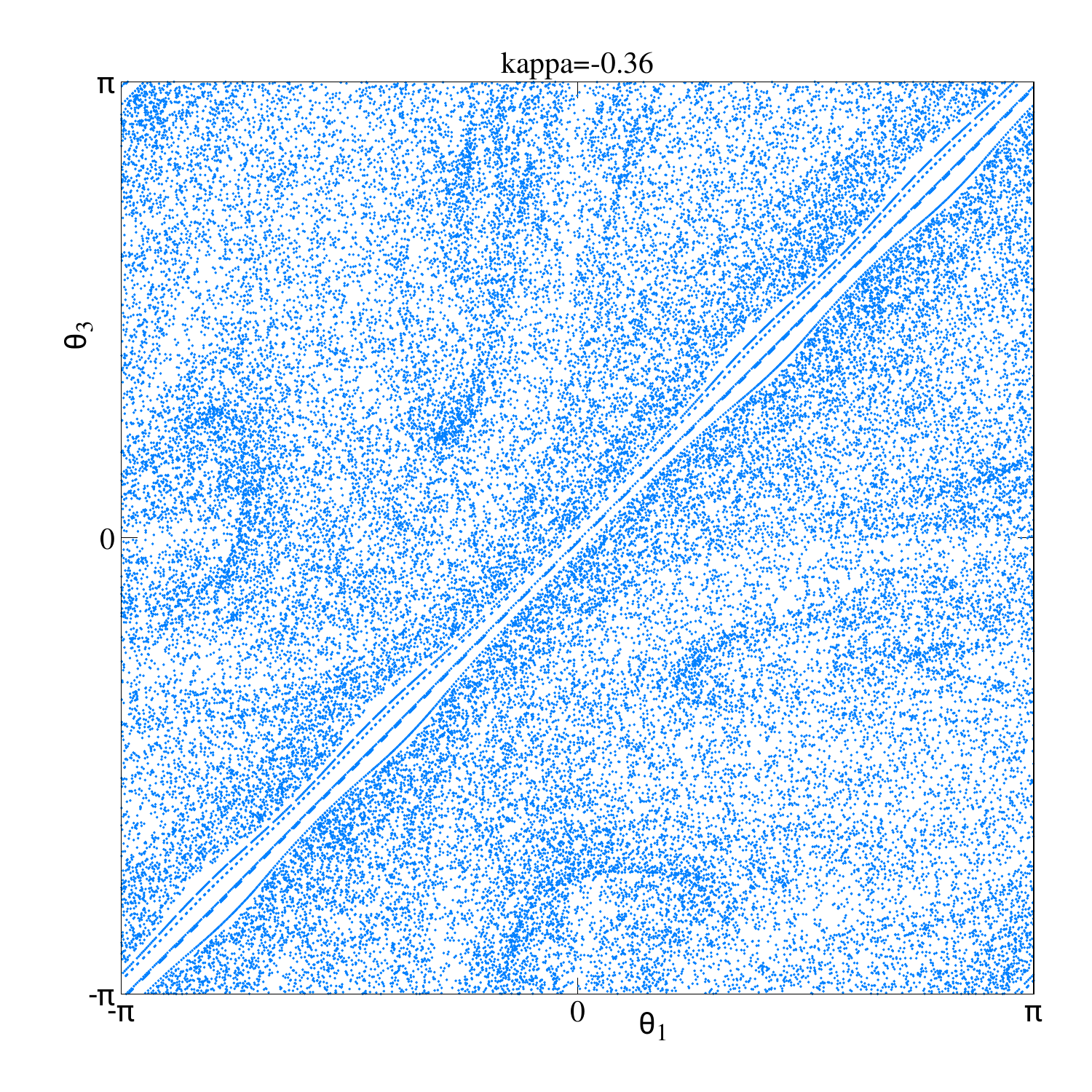}
\caption{Poincar\'e map (section $\theta_2=\pi$. Parameters $\eta_1=\eta_3=1,\;\eta_2=0.8$. Each plot is constructed from $100$ trajectories starting on the fixed set symmetry line $\theta_3=-\theta_1$. }
\label{fig:sym5}
\end{figure}

Here we consider system~\eqref{eq:tn3} in the case where theta-neurons $1,3$ are identical but different from theta-neuron $2$. Such a system possesses both involutions $\mathcal{R}_{1,2}$.
In Fig.~\ref{fig:sym5} we show Poincar\'e maps for several values of the coupling parameter $\kappa$, demonstrating situations of regular dynamics ($\kappa=-0.15$), of mixed phase space ($\kappa=-0.22$ and $\kappa=-0.28$), and of nearly complete chaos ($\kappa=-0.36$). Such phase portraits are typical for two-dimensional area-preserving maps \new{(although the maps in Fig.~\ref{fig:sym5} are not area-preserving, as can be seen from the variations of density in chaotic domains)}. This example shows that here the reversible dynamics is conservative.   
\subsection{Absence of permutation symmetry}
\begin{figure} [!h]
\centering
\includegraphics[width=\columnwidth]{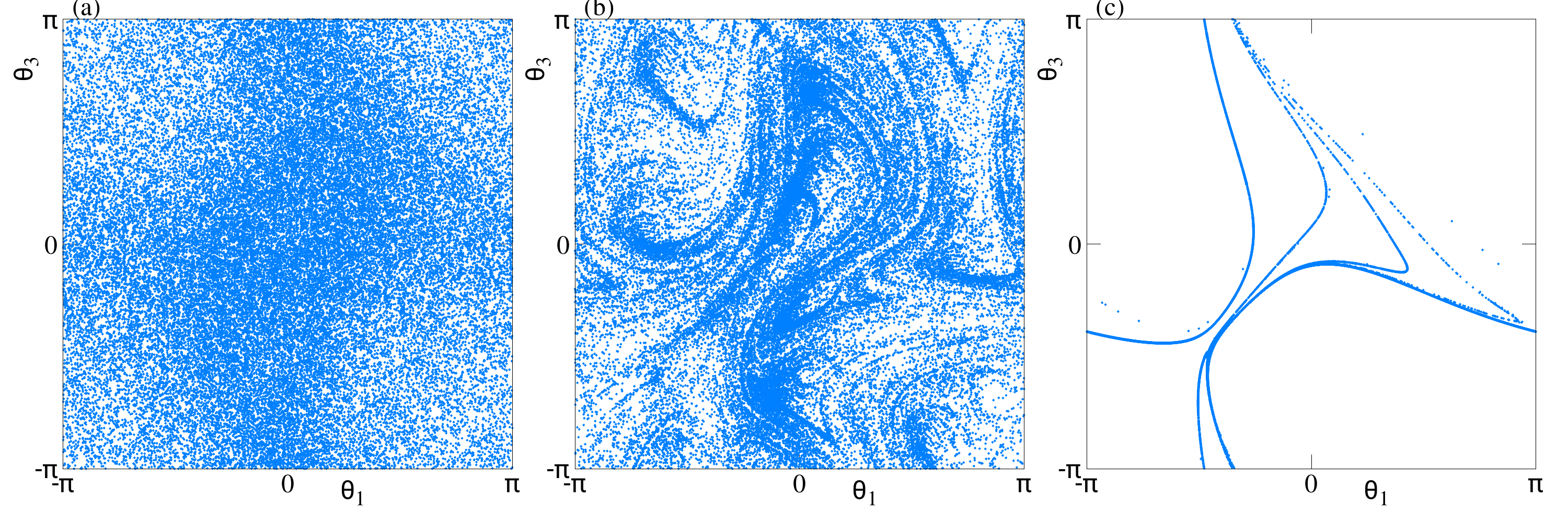}
\caption{Poincar\'e map (section $\theta_2=\pi$. Parameters $\eta_1=0.7,\;\eta_2=0.8,\;\eta_3=0.9$. Panel (a): $\kappa=-0.2$, panel (b): $\kappa=-0.3$, panel (c): $\kappa=-0.55$. Each plot uses ten different trajectories, with initial transients omitted.}
\label{fig:sym6}
\end{figure}

Here we consider the case without permutation symmetry, where only the involution $\mathcal{R}_1$ holds. For system~\eqref{eq:tn3} this occurs if all three parameters $\eta_{1,2,3}$ are different. According to general considerations in Section~\ref{sec:3}, in such a case one expects to observe generic dissipative dynamics, where chaotic sets  (strange attractors) do not depend on initial conditions (unless there is multistability with several coexisting attractors). Examples presented in Fig.~\ref{fig:sym6} confirm this: different initial conditions produce the same chaotic sets.

In Fig.~\ref{fig:sym6} we present three characteristic types of attracting sets. The set for $\kappa=-0.2$ (panel (a)) looks like a smooth continuous distribution. The chaotic set at $\kappa=-0.3$ (panel (b)) has a highly non-uniform measure, although there appear to be no voids.
For $\kappa=-0.55$ (panel (c)), one observes a quasi-one-dimensional attractor, concentrated along lines. 

To further characterize these structures, we calculated all three Lyapunov exponents of the dynamical equations~\eqref{eq:tn3}, \new{using the Benettin method~\cite{pikovsky2016lyapunov}}. Because the system is autonomous, one exponent vanishes (numerics yield values not exceeding $10^{-7}$). In the case of chaos, the largest exponent $\lambda_+$ is positive, and the smallest $\lambda_-$ is negative. According to the Kaplan-Yorke formula~\cite{Ott-book-02}, these Lyapunov exponents yield the information dimension of the chaotic set in the three-dimensional phase space as $D_1=2+\lambda_+/|\lambda_-|$. For the situations presented in Fig~\ref{fig:sym6} we have found the following values: $\lambda_+(\kappa=-0.2)\approx 0.0111$ and $D_1(\kappa=-0.2)\approx 2.999$; $\lambda_+(\kappa=-0.3)\approx 0.0538$ and $D_1(\kappa=-0.3)\approx 2.922$; $\lambda_+(\kappa=-0.55)\approx 0.068$ and $D_1(\kappa=-0.55)\approx 2.11$.  In addition, one can estimate the box-counting dimension $D_0$. For parameters $\kappa=-0.2$, $\kappa=-0.3$, the support of the invariant measure for the Poincar\'e map according to Figs.~\ref{fig:sym6}(a,b) is the full torus $0\leq\theta_{1,3}<2\pi$, thus $D_0=3$. For $\kappa=-0.55$ (Fig.~\ref{fig:sym6}(c)) the attractor in the Poincar\'e map is nearly one-dimensional, thus $D_0(\kappa=-0.55)$ is close to $2$. 

These estimations of dimensions show that the chaotic set at $\kappa=-0.2$ (Fig.~\ref{fig:sym6}(a)) appears not to be a fractal, with a smooth distribution of the invariant measure. The positive and the negative Lyapunov exponents nearly coincide, making this chaotic set similar to invariant chaotic sets in area-preserving maps. 

The chaotic set at $\kappa=-0.3$  (Fig.~\ref{fig:sym6}(b)) possesses a multifractal invariant measure, but is geometrically not a fractal \new{(the measure has no voids)}. Such maps of a two-dimensional torus appear, in particular, if one adds some dissipation to an area-preserving chaotic map; see examples in~\cite{Chigarev-Kazakov-Pikovsky-21} for combinations of conservative Anosov and Chirikov maps with a dissipative M\"obius transformation.

Only at $\kappa=-0.55$  (Fig.~\ref{fig:sym6}(c)) is the chaotic set a fractal both in the geometrical sense \new{(the box-counting dimension is less than $2$)} and with regard to the invariant measure \new{(the information dimension is less than $2$)}. Such attractors are typical for two-dimensional dissipative maps of a plane.

\begin{figure} [!h]
\centering
\includegraphics[width=0.5\columnwidth]{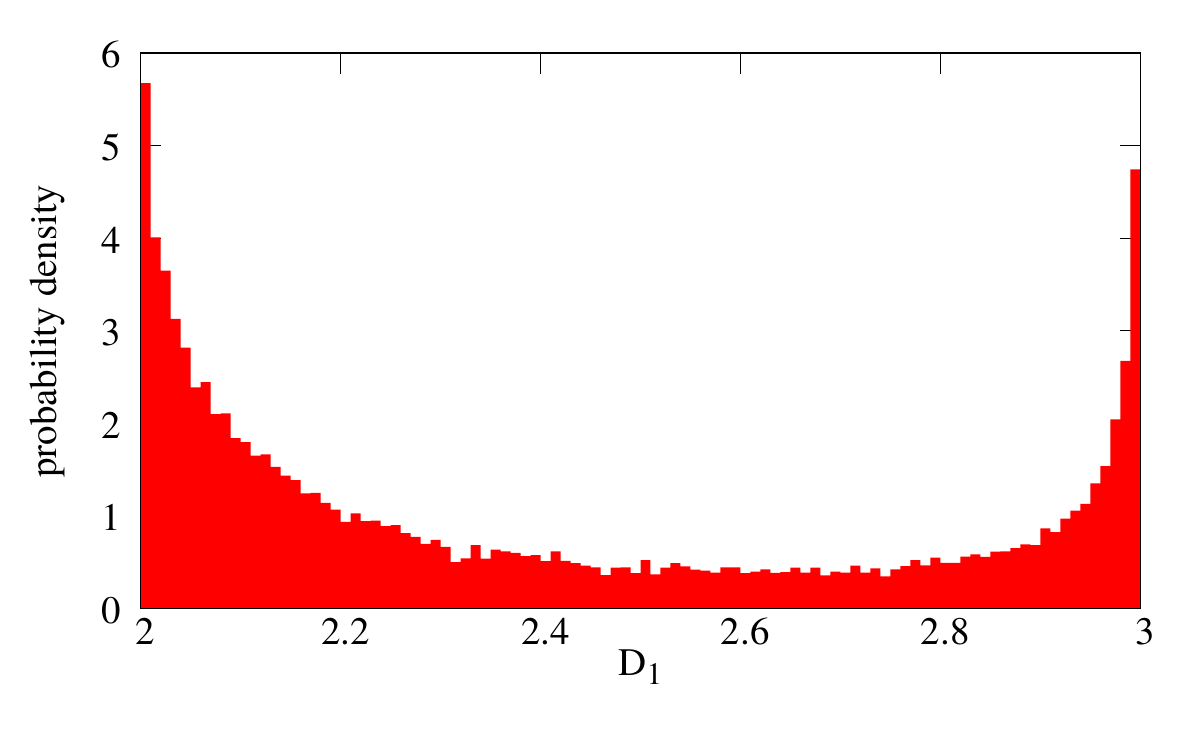}
\caption{A histogram of the Lyapunov dimensions for the ensemble of three coupled theta-neurons with random parameters as described in the text. The number of bins is $100$.}
\label{fig:dim}
\end{figure}

We have explored how often the three types of chaos illustrated in Fig.~\ref{fig:sym6} occur in three coupled theta-neurons by virtue of a statistical analysis. We generalized system~\eqref{eq:tn3} to have not only different parameters $\eta$, but also different coupling constants $\kappa_{ij}$, and simulated an ensemble of systems where $\eta_i$ are i.i.d. random numbers from a uniform distribution $0\leq\eta\leq 1$, and $\kappa_{ij}$ are i.i.d. random numbers from a Gaussian distribution with zero mean and unit variance. We calculate all Lyapunov exponents for each system and select only chaotic cases with $\lambda_+>10^{-5}$. In this way, we obtain an ensemble of Lyapunov dimensions $D_1$, whose distribution is shown in Fig.~\ref{fig:dim}.

One can see that the distribution has a large peak at $D_1\approx 2$, i.e. for quasi-one-dimensional attractors in the Poincar\'e map as in Fig.~\ref{fig:sym6}(c), and a smaller peak at $D_1\approx 3$, i.e. for chaotic sets with a smooth invariant measure as in Fig.~\ref{fig:sym6}(a). In between, one has a variety of fractal sets like in Fig.~\ref{fig:sym6}(b). This shows that all three types of chaos occur frequently in three-dimensional systems on a torus describing coupled theta-neurons. 

\begin{figure} [!h]
\centering
\includegraphics[width=0.7\columnwidth]{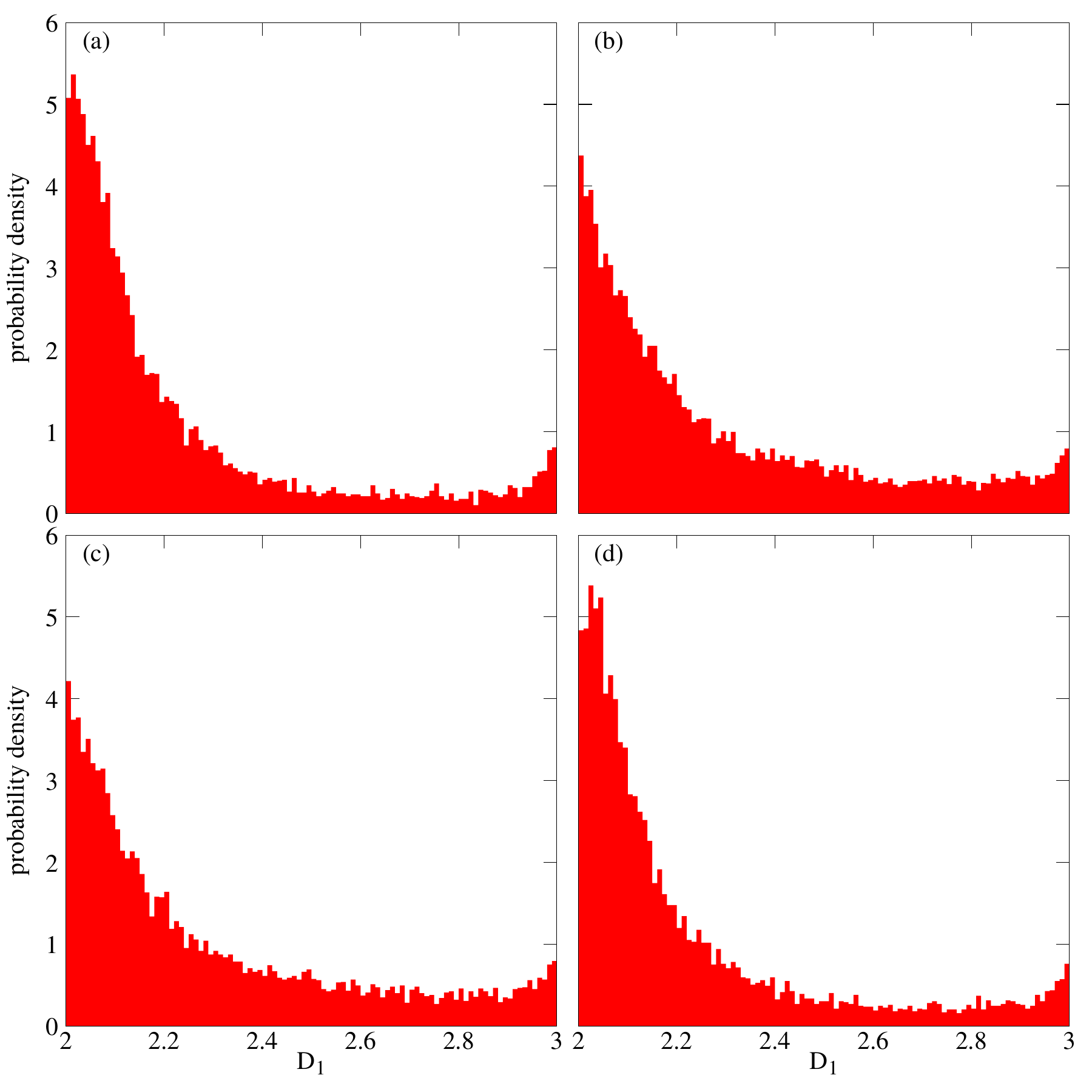}
\caption{A histogram of the Lyapunov dimensions for the ensemble of three Winfree oscillators with random parameters as described in the text. Panel markers (a-d) correspond to the types of the Winfree model as described in the text. The number of bins is $100$.}
\label{fig:windim}
\end{figure}

To test whether reversibility $\mathcal{R}_1$ plays a role in the distribution of information dimensions presented in Fig.~\ref{fig:dim}, we performed a similar analysis with a system of three coupled phase oscillators that does not possess any reversibility. We have studied three coupled Winfree oscillators 
\begin{equation}
\dot\theta_k=\w_k+S(\theta_k)\sum_{j\neq k} J_{kj} P(\theta_j),\quad k=1,2,3\;.
\label{eq:win}
\end{equation}
Here for the phase sensitivity function $S(\theta)$ and for the forcing $P(\theta)$ we used 4 different combinations: (a) $S(\theta)=\cos\theta,\;P(\theta)=\cos\theta$; (b) $S(\theta)=\cos\theta,\;P(\theta)=\sin\theta$; (c)   $S(\theta)=\sin\theta,\;P(\theta)=\cos\theta$; (d)   $S(\theta)=\sin\theta,\;P(\theta)=\sin\theta$. According to the discussion in Section~\ref{sec:3}, cases (a) and (d) fulfill reversibility of type $\mathcal{R}_1$, while cases (b,c) are not reversible. We performed a statistical analysis of the Lyapunov dimensions of chaotic regimes in \eqref{eq:win}, similar to that presented in Fig.~\ref{fig:dim}. For each case, we considered an ensemble of systems with uniformly distributed frequencies $0.5\leq \w_k\leq 1.5$ and coupling constants drawn from a Gaussian distribution with unit variance and zero mean. The resulting distributions of the Lyapunov dimension are presented in Fig.~\ref{fig:windim}. One can see that there is no large difference between cases (a-d). In all variants, there is a strong peak close to $D_1=2$ (strongly dissipative attractors) and a weaker peak close to $D_1=3$ (non-fractal chaotic sets).

\section{Conclusions}
First, we clarified the role of reversibility in the dynamics of three coupled phase oscillators. We have shown that not every reversibility results in conservative dynamics; to possess this property, the dimension of the fixed set of the corresponding involution should be large enough. Therefore, attribution of the observed conservative chaotic dynamics to the trivial reversibility appearing if the r.h.s. of the dynamical equations contain only cosine functions of the phases~\cite{laing2018chaos} appears incorrect, because the dimension of the fixed set is zero (one point). To observe conservative chaotic dynamics, the dynamical equations need additional permutation symmetry. We illustrated this with three coupled theta-neurons, but other models, like the Winfree model, also possess this property.

\new{Our second observation is that in the model of three coupled theta-neurons possessing a reversibility with a fixed set of high dimension, the conservative dynamics seemingly is not intertwined with attractors/repellers. This conservative dynamics, as Figs.~\ref{fig:sym3},\ref{fig:sym5} show, consists of invariant chaotic sets intermingled with families of tori. We have not observed any macroscopic attractor/repeller in the examples presented in these figures. On the other hand, we cannot exclude the existence of stable periodic orbits at extremely small scales (i.e. with extremely small basins). Such orbits have been proven to exist in small neighborhoods of elliptic symmetric (with respect to reversibility) periodic orbits~\cite{Gonchenko_etal-14}; our calculations are not detailed enough to observe them.}

\new{Third, we addressed a question, whether an observation of conservative chaos implies reversibility.}
Generally, in a system possessing reversibility with zero-dimensional fixed set, dissipative chaos is observed. However, for some values of parameters, effective dissipation (the sum of the positive and negative Lyapunov exponents) nearly vanishes, and the chaotic set is not fractal, but possesses a seemingly smooth measure. \new{We have shown that this happens also in arbitrary, non-reversible systems like Winfree oscillators. It is worth mentioning here that generic (not only reversible) systems of coupled phase oscillators live on a torus, and if there are parts of the phase space where phase volume shrinks, there are other parts where it expands. Thus, if the invariant measure is properly distributed on these domains, on average the phase volume can be conserved.  We stress here that our attribution of chaos as a conservative one is based on numerics yielding a nearly vanishing average shrinking rate of the phase volume. Therefore, we can hardly distinguish genuine conservation of the phase volume on average from an extremely weak compression of the phase volume.} Typically, conservative chaos happens close to situations with quasiperiodic three-torus dynamics. \new{Our conclusion is that observation of such a conservative chaos does not imply any hidden reversibility.}  It appears that such a ``transition'' from torus to ``conservative'' chaos (i.e. to a chaotic set on which the phase volume is nearly conserved) has not been addressed in its full complexity in the literature~\cite{kim1985renormalization,baesens1991three,stankevich2021chaos,grines2022origin}. \new{This appears to be an interesting subject for further investigations.}

Finally, we note that one can define strictly conservative (i.e., conserving phase volume) phase dynamics~\cite{Pikovsky-26b} which begets conservative chaos.

\acknowledgments 
The author thanks M. Zaks, C. Laing, and O. Omelchenko for useful discussions.

\section*{Data availability}
All numerical experiments are described in the paper and can be reproduced without additional information.

\bibliography{reversibility}

@book{Ott-book-02,
	author = {E. Ott},
	title = {Chaos in Dynamical Systems},
	publisher = {Cambridge Univ.  Press, 2nd edition},
	year = {2002},
	address = {Cambridge}}

@article{Popovych-Maistrenko-Tass-05,
  title = {Phase chaos in coupled oscillators},
  author = {Popovych, Oleksandr V. and Maistrenko, Yuri L. and Tass, Peter A.},
  journal = {Phys. Rev. E},
  volume = {71},
  issue = {6},
  pages = {065201},
  numpages = {4},
  year = {2005},
  month = {Jun},
  publisher = {American Physical Society},
}

@book{Kuramoto-84,
	author = {Y. Kuramoto},
	title = {Chemical Oscillations, Waves and Turbulence},
	publisher = {Springer},
	year = {1984},
	address = {Berlin}}

@book{pikovsky2016lyapunov,
  title={Lyapunov exponents: a tool to explore complex dynamics},
  author={Pikovsky, Arkady and Politi, Antonio},
  year={2016},
  publisher={Cambridge University Press}
}

@article{augustsson2024co,
  title={Co-evolutionary dynamics for two adaptively coupled theta neurons},
  author={Augustsson, Felix and Martens, Erik A},
  journal={Chaos: An Interdisciplinary Journal of Nonlinear Science},
  volume={34},
  number={11},
  year={2024},
  publisher={AIP Publishing}
}

@article{laing2018chaos,
  title={Chaos in small networks of theta neurons},
  author={Laing, Carlo R},
  journal={Chaos: An Interdisciplinary Journal of Nonlinear Science},
  volume={28},
  number={7},
  year={2018},
  publisher={AIP Publishing}
}

@article{burylko2023time,
  title={Time-reversible dynamics in a system of two coupled active rotators},
  author={Burylko, Oleksandr and Wolfrum, Matthias and Yanchuk, Serhiy and Kurths, J{\"u}rgen},
  journal={Proceedings of the Royal Society A: Mathematical, Physical and Engineering Sciences},
  volume={479},
  number={2278},
  year={2023},
  publisher={The Royal Society}
}

@article{lerman2012breakdown,
  title={Breakdown of symmetry in reversible systems},
  author={Lerman, Lev M and Turaev, Dimitry},
  journal={Regular and Chaotic Dynamics},
  volume={17},
  number={3},
  pages={318--336},
  year={2012},
  publisher={Springer}
}

@article{gonchenko2017phenomenon,
  title={On the phenomenon of mixed dynamics in {P}ikovsky-{T}opaj system of coupled rotators},
  author={Gonchenko, Alexander S and Gonchenko, Sergey V and Kazakov, Alexey O and Turaev, Dmitry V},
  journal={Physica D: Nonlinear Phenomena},
  volume={350},
  pages={45--57},
  year={2017},
  publisher={Elsevier}
}

@article{lamb1998time,
  title={Time-reversal symmetry in dynamical systems: a survey},
  author={Lamb, Jeroen SW and Roberts, John AG},
  journal={Physica D: Nonlinear Phenomena},
  volume={112},
  number={1-2},
  pages={1--39},
  year={1998},
  publisher={Elsevier}
}

@article{Topaj-Pikovsky-02,
	author = {D. Topaj and A. Pikovsky},
	title = {Reversibility versus synchronization in oscillator lattices},
	journal = {Physica D},
	year = {2002},
	volume = {170},
	number = {2},
	pages = {118-130}}

@article{burylko2018coexistence,
  title={Coexistence of {H}amiltonian-like and dissipative dynamics in rings of coupled phase oscillators with skew-symmetric coupling},
  author={Burylko, Oleksandr and Mielke, Alexander and Wolfrum, Matthias and Yanchuk, Serhiy},
  journal={SIAM Journal on Applied Dynamical Systems},
  volume={17},
  number={3},
  pages={2076--2105},
  year={2018},
  publisher={SIAM}
}

@incollection{gutkin2022theta,
  title={Theta neuron model},
  author={Gutkin, Boris},
  booktitle={Encyclopedia of Computational Neuroscience},
  pages={3412--3419},
  year={2022},
  publisher={Springer}
}

@article{baesens1991three,
  title={Three coupled oscillators: mode-locking, global bifurcations and toroidal chaos},
  author={Baesens, Claude and Guckenheimer, John and Kim, Seunghwan and MacKay, Robert S},
  journal={Physica D: Nonlinear Phenomena},
  volume={49},
  number={3},
  pages={387--475},
  year={1991},
  publisher={Elsevier}
}

@article{ariaratnam2001phase,
  title={Phase diagram for the {W}infree model of coupled nonlinear oscillators},
  author={Ariaratnam, Joel T and Strogatz, Steven H},
  journal={Phys. Rev. Lett.},
  volume={86},
  number={19},
  pages={4278},
  year={2001},
  publisher={APS}
}

@article{Chigarev-Kazakov-Pikovsky-21,
author = {Chigarev, Vladimir  and Kazakov, Alexey  and Pikovsky, Arkady },
title = {Mutual singularities of overlapping attractor and repeller},
journal = {Chaos},
volume = {31},
number = {8},
pages = {083127},
year = {2021}
}

@article{stankevich2021chaos,
  title={Chaos and hyperchaos arising from the destruction of multifrequency tori},
  author={Stankevich, NV and Kuznetsov, AP and Seleznev, EP},
  journal={Chaos, Solitons \& Fractals},
  volume={147},
  pages={110998},
  year={2021},
  publisher={Elsevier}
}

@article{grines2022origin,
  title={On the origin of chaotic attractors with two zero {L}yapunov exponents in a system of five biharmonically coupled phase oscillators},
  author={Grines, Evgeny A and Kazakov, Alexey and Sataev, Igor R},
  journal={Chaos: An Interdisciplinary Journal of Nonlinear Science},
  volume={32},
  number={9},
  year={2022},
  publisher={AIP Publishing}
}

@article{kim1985renormalization,
  title={Renormalization of mappings of the two-torus},
  author={Kim, Seung-{H}wan and Ostlund, Stellan},
  journal={Phys. Rev. Lett.},
  volume={55},
  number={11},
  pages={1165},
  year={1985},
  publisher={APS}
}

@article{nakao2016phase,
  title={Phase reduction approach to synchronisation of nonlinear oscillators},
  author={Nakao, Hiroya},
  journal={Contemporary physics},
  volume={57},
  number={2},
  pages={188--214},
  year={2016},
  publisher={Taylor \& Francis}
}

@article{monga2019phase,
  title={Phase reduction and phase-based optimal control for biological systems: a tutorial},
  author={Monga, Bharat and Wilson, Dan and Matchen, Tim and Moehlis, Jeff},
  journal={Biological cybernetics},
  volume={113},
  number={1},
  pages={11--46},
  year={2019},
  publisher={Springer}
}

@article{bick2011chaos,
  title={Chaos in symmetric phase oscillator networks},
  author={Bick, Christian and Timme, Marc and Paulikat, Danilo and Rathlev, Dirk and Ashwin, Peter},
  journal={Phys. Rev. Lett.},
  volume={107},
  number={24},
  pages={244101},
  year={2011},
  publisher={APS}
}

@article{bick2016chaos,
  title={Chaos in generically coupled phase oscillator networks with nonpairwise interactions},
  author={Bick, Christian and Ashwin, Peter and Rodrigues, Ana},
  journal={Chaos: An Interdisciplinary Journal of Nonlinear Science},
  volume={26},
  number={9},
  year={2016},
  publisher={AIP Publishing}
}

@article{grebogi1985attractors,
  title={Attractors on an {N}-torus: Quasiperiodicity versus chaos},
  author={Grebogi, Celso and Ott, Edward and Yorke, James A},
  journal={Physica D: Nonlinear Phenomena},
  volume={15},
  number={3},
  pages={354--373},
  year={1985},
  publisher={Elsevier}
}

@article{newhouse1978occurrence,
  title={Occurrence of strange axiom {A} attractors near quasi periodic flows on ${T}^m, m\geq 3$},
  author={Newhouse, Sheldon and Ruelle, David and Takens, Floris},
  journal={Communications in Mathematical Physics},
  volume={64},
  number={1},
  pages={35--40},
  year={1978},
  publisher={Springer}
}

@book{Sevrjuk-86,
	author = {M. B. Sevrjuk},
	title = {Reversible Systems},
	publisher = {Springer Lecture Notes in Mathematics, v. 1211},
	year = {1986},
	address = {Berlin}}

@article{Pikovsky-26b,
doi = {10.1088/2632-072X/ae669b},
url = {https://doi.org/10.1088/2632-072X/ae669b},
year = {2026},
month = {may},
publisher = {IOP Publishing},
volume = {7},
number = {2},
pages = {025008},
author = {Pikovsky, Arkady},
title = {Conservative dynamics in phase oscillator networks},
journal = {Journal of Physics: Complexity}
}

@incollection{burylko2025reversible,
  title={Reversible saddle-node separatrix-loop bifurcation},
  author={Burylko, Oleksandr and Wolfrum, Matthias and Yanchuk, Serhiy},
  booktitle={Analytical and Approximate Methods for Complex Dynamical Systems},
  pages={101--119},
  year={2025},
  publisher={Springer}
}

@article{wagenknecht2002homoclinic,
  title={About a homoclinic pitchfork bifurcation in reversible systems with additional {Z2}-symmetry},
  author={Wagenknecht, Thomas},
  journal={Nonlinearity},
  volume={15},
  number={6},
  pages={2097--2119},
  year={2002}
}

@article{wagenknecht2005two,
  title={Two-heteroclinic orbits emerging in the reversible homoclinic pitchfork bifurcation},
  author={Wagenknecht, Thomas},
  journal={Nonlinearity},
  volume={18},
  number={2},
  pages={527--542},
  year={2005}
}

@article{xu2008codimension,
  title={Codimension 3 heteroclinic bifurcations with orbit and inclination flips in reversible systems},
  author={Xu, Yancong and Zhu, Deming and Geng, Fengjie},
  journal={International Journal of Bifurcation and Chaos},
  volume={18},
  number={12},
  pages={3689--3701},
  year={2008},
  publisher={World Scientific}
}

@article{politi1986coexistence,
  title={Coexistence of conservative and dissipative behavior in reversible dynamical systems},
  author={Politi, A and Oppo, GL and Badii, R},
  journal={Physical Review A},
  volume={33},
  number={6},
  pages={4055},
  year={1986},
  publisher={APS}
}

@article{roberts1992chaos,
  title={Chaos and time-reversal symmetry. Order and chaos in reversible dynamical systems},
  author={Roberts, John AG and Quispel, GRW1173588},
  journal={Physics Reports},
  volume={216},
  number={2-3},
  pages={63--177},
  year={1992},
  publisher={Elsevier}
}

@article{tiwari2024new,
  title={A new time-reversible {3D} chaotic system with coexisting dissipative and conservative behaviors and its active non-linear control},
  author={Tiwari, Ankit and Nathasarma, Rahash and Roy, Binoy Krishna},
  journal={Journal of the Franklin Institute},
  volume={361},
  number={4},
  pages={106637},
  year={2024},
  publisher={Elsevier}
}

@article{emelianova2020third,
  title={The third type of chaos in a system of two adaptively coupled phase oscillators},
  author={Emelianova, Anastasiia A and Nekorkin, Vladimir I},
  journal={Chaos: An Interdisciplinary Journal of Nonlinear Science},
  volume={30},
  number={5},
  year={2020},
  publisher={AIP Publishing}
}

@article{kazakov2019appearance,
  title={On the appearance of mixed dynamics as a result of collision of strange attractors and repellers in reversible systems},
  author={Kazakov, AO},
  journal={Radiophysics and Quantum Electronics},
  volume={61},
  number={8},
  pages={650--658},
  year={2019},
  publisher={Springer}
}

@article{emelianova2021emergence,
  title={Emergence and synchronization of a reversible core in a system of forced adaptively coupled {K}uramoto oscillators},
  author={Emelianova, Anastasiia A and Nekorkin, Vladimir I},
  journal={Chaos: An Interdisciplinary Journal of Nonlinear Science},
  volume={31},
  number={3},
  year={2021},
  publisher={AIP Publishing}
}

@article{li2022multi,
  title={Multi-parameter analysis of transition from conservative to dissipative behaviors for a reversible dynamic system},
  author={Li, Yue and Yuan, Mingfeng and Chen, Zengqiang},
  journal={Chaos, Solitons \& Fractals},
  volume={159},
  pages={112114},
  year={2022},
  publisher={Elsevier}
}

@article{tsang1991reversibility,
  title={Reversibility and noise sensitivity of {J}osephson arrays},
  author={Tsang, Kwok Yeung and Mirollo, Renato E and Strogatz, Steven H and Wiesenfeld, Kurt},
  journal={Physical review letters},
  volume={66},
  number={8},
  pages={1094},
  year={1991},
  publisher={APS}
}

@article{quispel1989conservative,
  title={Conservative and dissipative behaviour in reversible dynamical systems},
  author={Quispel, GRW and Roberts, JAG},
  journal={Physics Letters A},
  volume={135},
  number={6-7},
  pages={337--342},
  year={1989},
  publisher={Elsevier}
}

@article{altmann2006nontwist,
  title={Nontwist non-{H}amiltonian systems},
  author={Altmann, EG and Cristadoro, Giampaolo and Paz{\'o}, D},
  journal={Physical Review E—Statistical, Nonlinear, and Soft Matter Physics},
  volume={73},
  number={5},
  pages={056201},
  year={2006},
  publisher={APS}
}

@article{bolotin2001local,
  title={Local and global control of high-period unstable orbits in reversible maps},
  author={Bolotin, Yu L and Gonchar, V Yu and Krokhin, AA and Hern{\'a}ndez-Tejeda, PH and Tur, A and Yanovsky, VV},
  journal={Physical Review E},
  volume={64},
  number={2},
  pages={026218},
  year={2001},
  publisher={APS}
}

@article{kazakov2018scenario,
  title={On a scenario of onset of strongly dissipative mixed dynamics},
  author={Kazakov, Alexey},
  journal={arXiv preprint arXiv:1801.00150},
  year={2018}
}

@article{delshams2013abundance,
  title={Abundance of attracting, repelling and elliptic periodic orbits in two-dimensional reversible maps},
  author={Delshams, A and Gonchenko, SV and Gonchenko, VS and L{\'a}zaro, JT and Stenkin, O},
  journal={Nonlinearity},
  volume={26},
  number={1},
  pages={1--33},
  year={2013},
  publisher={IOP Publishing}
}

@article{ariel2020conservative,
  title={Conservative, dissipative and super-diffusive behavior of a particle propelled in a regular flow},
  author={Ariel, Gil and Schiff, Jeremy},
  journal={Physica D: Nonlinear Phenomena},
  volume={411},
  pages={132584},
  year={2020},
  publisher={Elsevier}
}

@article{whitney2024ballistic,
  title={Ballistic to diffusive transition for swimmers in a periodic vortex array},
  author={Whitney, Taylor J and Mitchell, Kevin A},
  journal={Physical Review E},
  volume={110},
  number={3},
  pages={034203},
  year={2024},
  publisher={APS}
}

@article{Gonchenko_etal-14,
  title={Attractors and Repellers Near Generic Elliptic Points
of Reversible Maps},
  author={S. V. Gonchenko and J. S. W. Lamb and I. Rios and D. Turaev},
  journal={Doklady Mathematics},
  volume={89},
  number={1},
  pages={65-67},
  year={2014}
}

@article{kruglov2019dynamics,
  title={Dynamics of phases and chaos in models of locally coupled conservative or dissipative oscillators},
  author={Kruglov, Vyacheslav P and Kuznetsov, Sergey P},
  journal={arXiv preprint arXiv:1906.10451},
  year={2019}
}

@article{gonchenko20221,
  title={On 1:3 resonance under reversible perturbations of conservative cubic {H}{\'e}non maps},
  author={Gonchenko, Marina S and Kazakov, Alexey O and Samylina, Evgeniya A and Shykhmamedov, Aikan},
  journal={Regular and Chaotic Dynamics},
  volume={27},
  number={2},
  pages={198--216},
  year={2022},
  publisher={Springer}
}

@article{lamb2004newhouse,
  title={Newhouse regions for reversible systems with infinitely many stable, unstable and elliptic periodic orbits},
  author={Lamb, Jeroen SW and Stenkin, Oleg V},
  journal={Nonlinearity},
  volume={17},
  number={4},
  pages={1217--1244},
  year={2004}
}

@book{Press-92,
author = {W. H. Press and S. T. Teukolsky and W. T. Vetterling and B. P. Flannery},
title = {Numerical Recipes in {C}: the Art of Scientific                 Computing},
publisher = {Cambridge University Press},
year = {1992},
address = {Cambridge, UK},
edition = {second}}

\end{document}